\documentclass[journal]{IEEEtran}

\usepackage[utf8]{inputenc}
\usepackage[T1]{fontenc}
\usepackage{amsmath,amssymb,amsfonts,amsthm}
\usepackage{algorithm}
\usepackage{algpseudocode}
\usepackage{cite}
\usepackage{url}

\let\epsilon\varepsilon
\let\phi\varphi

\newcommand{\msb}{\operatorname{msb}}
\newcommand{\pmsb}{\operatorname{pmsb}}
\newcommand{\red}{\operatorname{red}}

\newtheorem{theorem}{Theorem}

\newtheorem{remark}{Remark}

\begin{document}

\title{Arithmetic Coding as a Tool for Accelerating Constrained Codes}

\author{Boris~Ryabko%
\thanks{B.~Ryabko is with the Federal Research Center for Information and Computational Technologies, the Siberian State University of Telecommunications and Informatics, and Novosibirsk State University, Novosibirsk, Russia.}}

\maketitle

\begin{abstract}
We propose a constrained coding method that exponentially reduces the encoding and decoding time complexity compared to previously known approaches. The proposed method combines arithmetic coding with a compact floating-point representation of the conditional probabilities used during the coding process, achieving a redundancy of at most $3$ bits and a per-symbol time complexity of $O(\log^3 n)$ without performing arithmetic operations on $O(n)$-bit integers.
\end{abstract}


\section{Introduction}

\IEEEPARstart{C}{onstrained} codes have been widely used in telecommunications and data storage systems since the mid-20th century, and numerous effective constructions have been developed over the decades (see \cite{imm-rev, imm-book, zig, cold1, imm3, imm4, dna} and the references therein).

To clarify the problem setting, we briefly recall two major classes of constrained codes encountered in applications: codes with local constraints and codes with global constraints. An example of the first class is a code whose codewords are binary sequences avoiding substrings from a specified forbidden set (for instance, excluding the substrings $010$ and $101$). An example of the second class is a constant-weight (or balanced) code whose codewords are binary sequences of a fixed even length containing an equal number of zeros and ones. In many practical systems, codewords must simultaneously satisfy constraints from both classes.

Among the general frameworks for constructing constrained codes \cite{imm-rev, imm-book, cold1}, Cover's enumerative coding method \cite{cover} provides a universal formula for encoding and decoding. However, Cover's approach relies on   combinatorial formulas that must be derived individually for each specific constraint set, which substantially restricts its applicability. In \cite{r}, a general method was introduced in which the quantities required for Cover's code are computed in polynomial time without relying on explicit combinatorial formulas, making it possible to construct constrained codes for problems that were previously intractable.

In practical implementations, code complexity---namely, the time complexity of encoding and decoding as well as the required memory---is of primary importance. Complexity is closely tied to code redundancy, defined as the difference between the codeword length of a given code and the minimum possible codeword length. For example, if one needs to represent binary sequences of even length $n$ with equal numbers of $0$s and $1$s as unconstrained binary blocks, there exists a code of length $\lceil \log \binom{n}{n/2} \rceil$, which is information-theoretically minimal (here and throughout, $\log = \log_2$). If another code uses blocks of length $L$, its redundancy is $L - \lceil \log \binom{n}{n/2} \rceil$.

Broadly speaking, known constrained coding schemes exhibit a trade-off between redundancy and computational complexity \cite{imm-rev, imm-book, imm3}. For instance, the codes in \cite{cover, r} achieve zero redundancy (i.e., minimal block length), but encoding and decoding a single symbol requires time proportional to $n$ or greater, which limits their use for large block lengths $n$. In \cite{rr}, a fast algorithm for Cover's code was proposed whose average encoding and decoding time per symbol is proportional to $\log^3 n$---exponentially faster than a direct implementation of \cite{cover, r}---yet it still requires multiplication and division on $O(n)$-bit integers.

In this paper, we propose a fast algorithm for implementing the constrained codes from \cite{cover, r}. Its encoding and decoding time per symbol does not exceed $O(\log^3 n)$, and it avoids operations on $O(n)$-bit words altogether while guaranteeing a redundancy of at most $3$ bits. Essentially, the proposed method combines the prefix-counting framework of \cite{cover, r} with finite-precision arithmetic coding \cite{rf, rez}.

\section{Preliminaries}

\subsection{Definitions}

Let $A = \{a_1, \dots, a_m\}$ be a finite alphabet of size $m = |A| \ge 2$, and let $S \subseteq A^n$ ($n \ge 1$) be a nonempty set of admissible sequences defined by given constraints. (In the two examples from Section~I, $S$ is either the set of binary words of length $n$ avoiding forbidden substrings or the set of balanced binary words of even length $n$.)

An encoder $f_e : S \to \{0,1\}^\mu$, $\mu \ge 1$, maps each constrained sequence in $S$ into a binary block of fixed length $\mu$, and a decoder $f_d : f_e(S) \to S$ satisfies $f_d(f_e(s)) = s$ for every $s \in S$. Note that in data transmission and storage applications where unconstrained user bits are mapped into constrained sequences in $S$, the roles of the encoder and decoder are naturally reversed: user bits 
are fed into $f_d$ to produce a sequence in $S$, while $f_e$ recovers the user bits from the channel output.

For a given code $f = (f_e, f_d)$, the redundancy is defined as
\begin{equation}\label{red}
\red(f) = \mu - \lceil \log |S| \rceil,
\end{equation}
where $\lceil \log |S| \rceil$ is the minimum possible fixed codeword length for $S$.

In practice, the applicability of constrained codes is often limited by their complexity. For example, a direct lookup table storing $f_e$ and $f_d$ is feasible only when the block length $n$ is very small, since the required memory grows exponentially with $n$.

\subsection{Cover's Enumerative Code}\label{cov}

We briefly review Cover's enumerative coding method \cite{cover}. Assume a total order $a_1 < a_2 < \dots < a_m$ on the alphabet $A$. For any prefix $x_1 \dots x_k \in A^k$ ($1 \le k \le n$), let $\wp(x_1 \dots x_k)$ denote the number of words in $S$ starting with $x_1 \dots x_k$, and let $\wp(\Lambda) = |S|$ for the empty prefix $\Lambda$.

Cover's encoder $f_c : S \to \{0, 1, \dots, |S|-1\}$ is defined by
\begin{equation}\label{N}
f_c(x_1 \dots x_n) = \sum_{i=1}^n \sum_{a < x_i} \wp(x_1 \dots x_{i-1} a).
\end{equation}

To decode an integer $\alpha = f_c(x_1 \dots x_n) \in \{0, \dots, |S|-1\}$, the decoder sequentially recovers $x_1, x_2, \dots, x_n$ as follows. At step $i = 1$, set $b_j = \wp(a_j)$ for $j = 1, \dots, m$, and define the cumulative counts $C_0 = 0$ and $C_j = \sum_{s=1}^j b_s$ for $j = 1, \dots, m$ (so that $C_m = |S|$). Find the unique index $j \in \{1, \dots, m\}$ such that
\[
C_{j-1} \le \alpha < C_j,
\]
and output $x_1 = a_j$. Update $\alpha \leftarrow \alpha - C_{j-1}$. At a general step $i \in \{2, \dots, n\}$, having already decoded $x_1 \dots x_{i-1}$, set $b_j = \wp(x_1 \dots x_{i-1} a_j)$ for $j = 1, \dots, m$, compute $C_0 = 0$ and $C_j = \sum_{s=1}^j b_s$, find $j$ satisfying $C_{j-1} \le \alpha < C_j$, output $x_i = a_j$, and update $\alpha \leftarrow \alpha - C_{j-1}$.

As an illustration, consider the set $B(n, \nu)$ of binary words of length $n$ with Hamming weight $\nu$ ($0 \le \nu \le n$), where $A = \{0, 1\}$ with $0 < 1$ and $\mu = \lceil \log \binom{n}{\nu} \rceil$. Using the standard convention $\binom{a}{b} = 0$ whenever $b < 0$ or $b > a$, we have
\begin{equation}\label{bin}
\wp(x_1 \dots x_{k-1} 0) = \binom{n - k}{\nu - \sum_{i=1}^{k-1} x_i}.
\end{equation}
Substituting \eqref{bin} into \eqref{N} yields
\[
f_c(x_1 \dots x_n) = \sum_{k=1}^n x_k \binom{n - k}{\nu - \sum_{i=1}^{k-1} x_i},
\]
a classical formula obtained in \cite{lynch, dav, babkin} prior to Cover's general formulation \cite{cover}. Clearly, the computational complexity of Cover's method is governed by the cost of evaluating $\wp(\cdot)$.

\subsection{Extension of Cover's Code Proposed in \cite{r}}\label{ryabko_ext}

For many complex constraints of practical interest, closed-form combinatorial expressions for $\wp(\cdot)$ are either excessively complicated or unknown. In \cite{r}, a general method was developed to compute $\wp(x_1 \dots x_k)$ directly in time polynomial in $n$ for virtually all constrained coding problems arising in practice, without requiring explicit combinatorial formulas.

\subsection{Finite-Precision Arithmetic Coding}\label{arc}

Arithmetic coding originated from the Shannon and Gilbert--Moore codes and Elias's iterative interval subdivision (see \cite{a1, a2}), and was developed into practical algorithms by Rissanen   \cite{a3, a5, a6} and Witten, Neal, and Cleary \cite{a1, a7}. Since the redundancy of an arithmetic code depends directly on register precision, we adopt the finite-precision formulation analyzed in \cite{rf} (see also \cite{rez}).

Consider encoding a message $u_1 \dots u_n \in A^n$ ($n \ge 1$) under conditional probabilities $p(u_i \mid u_1 \dots u_{i-1})$. For each $i = 1, \dots, n$ and $a_j \in A$ ($j = 1, \dots, m$), define the cumulative probabilities
\[
q(a_j \mid u_1 \dots u_{i-1}) = \sum_{s=1}^{j-1} p(a_s \mid u_1 \dots u_{i-1}),
\]
with $q(a_1 \mid u_1 \dots u_{i-1}) = 0$ and $q(a_{m+1} \mid u_1 \dots u_{i-1}) = 1$.

Before encoding, all nonzero conditional probabilities are quantized to binary fractions of the form $c / 2^\tau$, where $\tau \ge 1$ and $1 \le c \le 2^\tau - 1$, such that their sum equals $1$; any symbol with true conditional probability $0$ retains quantized probability $0$ (and hence an empty subinterval), whereas no positive probability is rounded down to $0$ (the minimum positive quantized probability is $2^{-\tau}$). To simplify notation, we denote the quantized conditional probabilities by $p(\cdot)$ and the corresponding integer cumulative counts in $\{0, 1, \dots, 2^\tau\}$ by
$$%
Q_j = 2^\tau q(a_j \mid u_1 \dots u_{i-1}), \quad $$ $$0 = Q_1 \le Q_2 \le \dots \le Q_{m+1} = 2^\tau.
$$

The coder maintains two $t$-bit integer registers $l$ and $h$ representing the lower (left) and upper (right) endpoints of the current interval $[l, h] \subseteq [0, 2^t - 1]$, an interval width variable $d$, and an underflow counter $s$. We assume $t > \tau + 2$. Let $\msb(\cdot)$ and $\pmsb(\cdot)$ denote the most significant bit and the second most significant bit of a $t$-bit register, respectively. The encoding and decoding procedures for a block $u_1 \dots u_n$ are summarized in Algorithms~\ref{alg:enc} and~\ref{alg:dec}.

\begin{algorithm}[t]
\caption{Finite-Precision Arithmetic Encoding}\label{alg:enc}
\begin{algorithmic}[1]
\State \textbf{Initialization:} $l \gets 0$, $h \gets 2^t - 1$, $s \gets 0$
\For{$k = 1$ \textbf{to} $n$}
    \State Let $u_k = a_j$ with cumulative counts $[Q_j, Q_{j+1})$
    \State $d \gets h - l + 1$
    \State $h \gets l + \lfloor d \cdot Q_{j+1} / 2^\tau \rfloor - 1$
    \State $l \gets l + \lfloor d \cdot Q_j / 2^\tau \rfloor$
    \While{$\msb(l) = \msb(h)$}
        \State Transmit $\msb(l)$
        \State Transmit $1 - \msb(l)$ repeated $s$ times; $s \gets 0$
        \State $l \gets (2l) \bmod 2^t$, \quad $h \gets (2h + 1) \bmod 2^t$
    \EndWhile
    \While{$\pmsb(l) = 1$ \textbf{and} $\pmsb(h) = 0$}
        \State $s \gets s + 1$
        \State $l \gets (2l) \bmod 2^t$, \quad $h \gets (2h + 1) \bmod 2^t$
        \State $\msb(l) \gets 0$, \quad $\msb(h) \gets 1$
    \EndWhile
\EndFor
\State \textbf{Termination:} $s \gets s + 1$; transmit $\pmsb(l)$ followed by $1 - \pmsb(l)$ repeated $s$ times (padded with zeros to fixed length $\mu$ if required).
\end{algorithmic}
\end{algorithm}

\begin{algorithm}[t]
\caption{Finite-Precision Arithmetic Decoding}\label{alg:dec}
\begin{algorithmic}[1]
\State \textbf{Initialization:} $l \gets 0$, $h \gets 2^t - 1$; read first $t$ bits of the codeword into $v$
\For{$k = 1$ \textbf{to} $n$}
    \State $d \gets h - l + 1$
    \State $z \gets \lfloor (2^\tau (v - l + 1) - 1) / d \rfloor$
    \State Find $j \in \{1, \dots, m\}$ such that $Q_j \le z < Q_{j+1}$
    \State Output $u_k \gets a_j$
    \State $h \gets l + \lfloor d \cdot Q_{j+1} / 2^\tau \rfloor - 1$
    \State $l \gets l + \lfloor d \cdot Q_j / 2^\tau \rfloor$
    \While{$\msb(l) = \msb(h)$}
        \State $v \gets ((2v) \bmod 2^t) + \text{next code bit}$
        \State $l \gets (2l) \bmod 2^t$, \quad $h \gets (2h + 1) \bmod 2^t$
    \EndWhile
    \State $b \gets \msb(v)$
    \While{$\pmsb(l) = 1$ \textbf{and} $\pmsb(h) = 0$}
        \State $v \gets ((2v) \bmod 2^t) + \text{next code bit}$
        \State $l \gets (2l) \bmod 2^t$, \quad $h \gets (2h + 1) \bmod 2^t$
        \State $\msb(v) \gets b$, \quad $\msb(l) \gets 0$, \quad $\msb(h) \gets 1$
    \EndWhile
\EndFor
\end{algorithmic}
\end{algorithm}

The following result was established in \cite{rf}.

\begin{theorem}[\cite{rf}]\label{thm:rf}
\begin{enumerate}
\item[(i)] For any probability distribution on $A^n$, the per-symbol redundancy $r_{\mathrm{ar}}$ of the arithmetic code described above satisfies
\begin{equation}\label{red1}
r_{\mathrm{ar}} \le |A| (\tau + \log e) 2^{-(t-2)} + \frac{2}{n}.
\end{equation}
\item[(ii)] Given the quantized cumulative counts $\{Q_j\}$, the time required to encode or decode a single symbol does not exceed $O(t^3)$ bit operations using standard (grade-school) multiplication and division.
\end{enumerate}
\end{theorem}

\section{Constrained Codes Based on Arithmetic Coding}

In this section, we apply finite-precision arithmetic coding to constrained sets $S \subseteq A^n$. Rather than computing integer enumerative indices of length $O(n)$ bits as in  \cite{cover, r}, we drive the arithmetic coder using the exact conditional probabilities of the uniform distribution over $S$.

Specifically, for any $x_1 \dots x_n \in S$ and each $i = 1, \dots, n$, define
\begin{equation}\label{prob}
p(x_i \mid x_1 \dots x_{i-1}) = \frac{\wp(x_1 \dots x_{i-1} x_i)}{\wp(x_1 \dots x_{i-1})},
\end{equation}
where $\wp(\Lambda) = |S|$ for $i = 1$. Whenever a symbol $a \in A$ cannot validly extend the prefix $x_1 \dots x_{i-1}$ in $S$, we have $\wp(x_1 \dots x_{i-1} a) = 0$ and thus $p(a \mid x_1 \dots x_{i-1}) = 0$. Such forbidden symbols are assigned zero quantized probability ($Q_{j+1} = Q_j$) so that the decoder can never output a sequence outside $S$, whereas all valid continuations with $\wp(x_1 \dots x_{i-1} a) > 0$ are quantized to multiples of $2^{-\tau}$ no smaller than $2^{-\tau}$.

\begin{theorem}\label{thm:main}
Let $A$ be a finite alphabet of size $|A| \ge 2$, and let $S \subseteq A^n$ ($n \ge 1$) be a nonempty constrained set. Suppose the arithmetic code of Section~\ref{arc} is applied to sequences $x_1 \dots x_n \in S$ using the conditional probability distribution \eqref{prob}.
\begin{enumerate}
\item[(i)] For any precision parameters $\tau \ge 1$ and $t > \tau + 2$, the redundancy \eqref{red} satisfies
\begin{equation}\label{eq:thm2_red}
\red(f) \le n |A| (\tau + \log e) 2^{-(t-2)} + 2.
\end{equation}
\item[(ii)] In particular, choosing
\[
\tau = \lceil \log(|A| + n) \rceil, \qquad t = 2\tau + \lceil \log(\tau + 2) \rceil + 2,
\]
the redundancy does not exceed $3$ bits (i.e., $\mu \le \lceil \log |S| \rceil + 3$). Moreover, given the $\tau$-bit quantized conditional probabilities \eqref{prob}, the time complexity of encoding or decoding a single symbol is $O(\log^3 n)$ bit operations using standard multiplication and division, without requiring arithmetic on $O(n)$-bit integers.
\end{enumerate}
\end{theorem}

\begin{IEEEproof}
Since $\wp(\Lambda) = |S|$ and $\wp(x_1 \dots x_n) = 1$ for every valid word $x_1 \dots x_n \in S$, the product of conditional probabilities in \eqref{prob} telescopes to
\[
\prod_{i=1}^n p(x_i \mid x_1 \dots x_{i-1}) = \frac{\wp(x_1)}{\wp(\Lambda)} \cdots \frac{\wp(x_1 \dots x_n)}{\wp(x_1 \dots x_{n-1})} = \frac{1}{|S|}.
\]
Taking negative base-$2$ logarithms gives the ideal Shannon code length for every $x_1 \dots x_n \in S$:
\begin{equation}\label{prod}
-\sum_{i=1}^n \log p(x_i \mid x_1 \dots x_{i-1}) = \log |S|.
\end{equation}

By Theorem~\ref{thm:rf}(i), the total output length $L(x_1 \dots x_n)$ produced by the arithmetic encoder on $x_1 \dots x_n \in S$ satisfies
\begin{align*}
L(x_1 \dots x_n) &\le -\sum_{i=1}^n \log p(x_i \mid x_1 \dots x_{i-1}) + n \cdot r_{\mathrm{ar}} \\
&\le \log |S| + n |A| (\tau + \log e) 2^{-(t-2)} + 2,
\end{align*}
where the second inequality follows from \eqref{red1} and \eqref{prod}. Padding every encoded block to a fixed integer length $\mu = \lceil \log |S| + n |A| (\tau + \log e) 2^{-(t-2)} + 2 \rceil$ and comparing with \eqref{red} yields \eqref{eq:thm2_red}, proving part~(i).

To prove part~(ii), substitute $\tau = \lceil \log(|A| + n) \rceil$ and $t = 2\tau + \lceil \log(\tau + 2) \rceil + 2$. Note that $2^\tau \ge |A| + n$ and
\[
2^{t-2} = 2^{2\tau} \cdot 2^{\lceil \log(\tau + 2) \rceil} \ge (|A| + n)^2 (\tau + 2).
\]
Therefore,
\[
n |A| (\tau + \log e) 2^{-(t-2)} \le \frac{n |A|}{(|A| + n)^2} \cdot \frac{\tau + \log e}{\tau + 2} < \frac{1}{4} \cdot 1 < 1,
\]
since $4 n |A| \le (|A| + n)^2$ and $\log e \approx 1.4427 < 2$. Consequently, $L(x_1 \dots x_n) < \log |S| + 3$, so choosing $\mu = \lceil \log |S| \rceil + 3$ suffices for every $x_1 \dots x_n \in S$, giving $\red(f) = \mu - \lceil \log |S| \rceil \le 3$ bits.

Finally, since $|A|$ is fixed, we have $\tau = O(\log n)$ and $t = O(\log n)$. By Theorem~\ref{thm:rf}(ii), the arithmetic coder and decoder perform at most $O(t^3) = O(\log^3 n)$ bit operations per symbol using standard multiplication and division on $t$-bit registers.
\end{IEEEproof}

\begin{remark}\label{rem:floating}
In Theorem~\ref{thm:main}, we consider grade-school multiplication and division of $\sigma$-bit integers, which has time complexity $O(\sigma^2)$, rather than asymptotically faster subquadratic algorithms intended for very large integers. In our setting, $\sigma = t = O(\log n)$, so standard $32$-bit or $64$-bit machine words are already sufficient for practically relevant block lengths $n$.

Furthermore, when the prefix counts $\wp(x_1 \dots x_k)$ are computed via the dynamic programming recursions of \cite{r}, one does not need to store or manipulate exact $O(n)$-bit integers: representing each count $\wp(\cdot)$ in floating-point form with an $O(\tau)$-bit mantissa and an $O(\log n)$-bit exponent allows all additions, multiplications, and ratios in \eqref{prob} to be evaluated to $\tau$-bit relative accuracy in $O(\tau^2) = O(\log^2 n)$ bit operations per state transition, completely eliminating $O(n)$-bit arithmetic across the entire pipeline.
\end{remark}

\section*{Acknowledgment}
The author would like to thank Google's 
Gemini AI assistant for helpful assistance in checking the English language, 
refining the exposition, and verifying the mathematical notation and proofs during the preparation of this manuscript.


\begin{thebibliography}{99}

\bibitem{imm-rev}
K.~A. Schouhamer Immink, ``Innovation in constrained codes,'' \emph{IEEE Commun. Mag.}, vol.~60, no.~10, pp.~20--24, Oct. 2022.

\bibitem{imm-book}
K.~A. Schouhamer Immink, \emph{Codes for Mass Data Storage Systems}, 2nd~ed. Eindhoven, The Netherlands: Shannon Foundation Publishers, 2004.

\bibitem{zig}
B.~H. Marcus, R.~M. Roth, and P.~H. Siegel, ``An introduction to coding for constrained systems,'' Lecture Notes, Oct. 2001.

\bibitem{cold1}
A.~Hareedy, B.~Dabak, and R.~Calderbank, ``The secret arithmetic of patterns: A general method for designing constrained codes based on lexicographic indexing,'' \emph{IEEE Trans. Inf. Theory}, vol.~68, no.~9, pp.~5747--5778, Sep. 2022.

\bibitem{imm3}
K.~A. Schouhamer Immink and J.~H. Weber, ``Very efficient balanced codes,'' \emph{IEEE J. Sel. Areas Commun.}, vol.~28, no.~2, pp.~188--192, Feb. 2010.

\bibitem{imm4}
J.~H. Weber, K.~A. Schouhamer Immink, P.~H. Siegel, and T.~G. Swart, ``Perspectives on balanced sequences,'' \emph{arXiv preprint arXiv:1301.6484}, Jan. 2013.

\bibitem{dna}
A.~Rasool, J.~Hong, Q.~Jiang, H.~Chen, and Q.~Qu, ``BO-DNA: Biologically optimized encoding model for a highly-reliable DNA data storage,'' \emph{Comput. Biol. Med.}, vol.~165, p.~107404, Oct. 2023.

\bibitem{cover}
T.~M. Cover, ``Enumerative source encoding,'' \emph{IEEE Trans. Inf. Theory}, vol.~IT-19, no.~1, pp.~73--77, Jan. 1973.

\bibitem{r}
B.~Ryabko, ``A general method for the development of constrained codes,'' \emph{IEEE Trans. Inf. Theory}, vol.~71, no.~5, pp.~3510--3515, May 2025.

\bibitem{rr}
B.~Ryabko, ``The fast enumeration of combinatorial objects,'' \emph{Discrete Math. Appl.}, vol.~10, no.~2, pp.~101--119, 1998. (See also \emph{arXiv:cs/0601069}.)

\bibitem{lynch}
T.~J. Lynch, ``Sequence time coding for data compression,'' \emph{Proc. IEEE}, vol.~54, no.~10, pp.~1490--1491, Oct. 1966.

\bibitem{dav}
L.~D. Davisson, ``Comments on `Sequence time coding for data compression','' \emph{Proc. IEEE}, vol.~54, no.~12, p.~2010, Dec. 1966.

\bibitem{babkin}
V.~F. Babkin, ``A method of universal coding with non-exponential labor consumption,'' \emph{Probl. Inf. Transm.}, vol.~7, no.~1, pp.~13--21, 1971.

\bibitem{a1}
I.~H. Witten, R.~M. Neal, and J.~G. Cleary, ``Arithmetic coding for data compression,'' \emph{Commun. ACM}, vol.~30, no.~6, pp.~520--540, Jun. 1987.

\bibitem{a2}
J.~J. Rissanen, ``Generalized Kraft inequality and arithmetic coding,'' \emph{IBM J. Res. Dev.}, vol.~20, no.~3, pp.~198--203, May 1976.

\bibitem{a3}
J.~J. Rissanen, ``Arithmetic codings as number representations,'' \emph{Acta Polytech. Scand. Math. Comput. Sci. Ser.}, no.~31, pp.~44--51, Dec. 1979.

\bibitem{a5}
J.~Rissanen and G.~G. Langdon, ``Arithmetic coding,'' \emph{IBM J. Res. Dev.}, vol.~23, no.~2, pp.~149--162, Mar. 1979.

\bibitem{a6}
J.~Rissanen and G.~G. Langdon, ``Universal modeling and coding,'' \emph{IEEE Trans. Inf. Theory}, vol.~IT-27, no.~1, pp.~12--23, Jan. 1981.

\bibitem{a7}
A.~Moffat, R.~M. Neal, and I.~H. Witten, ``Arithmetic coding revisited,'' \emph{ACM Trans. Inf. Syst.}, vol.~16, no.~3, pp.~256--294, Jul. 1998.

\bibitem{rf}
B.~Ryabko and A.~Fionov, ``An efficient method for adaptive arithmetic coding of sources with large alphabets,'' \emph{Probl. Inf. Transm.}, vol.~35, no.~4, pp.~369--380, 1999.

\bibitem{rez}
Y.~Reznik, ``On precision-redundancy relation in the design of source coding algorithms,'' \emph{arXiv preprint arXiv:0712.0057}, Dec. 2007.

\end{thebibliography}
\end{document}